\documentclass[12pt,a4paper]{article}

\usepackage{lmodern}
\usepackage{graphicx}
\usepackage{authblk}
\usepackage{amsmath}
\usepackage{amssymb}
\usepackage{float}
\usepackage[numbers,sort&compress]{natbib}
\usepackage[colorlinks=true,
            citecolor=black,
            linkcolor=black,
            urlcolor=black]{hyperref}
\usepackage{indentfirst,csquotes}

\AtBeginEnvironment{thebibliography}{\linespread{1}\selectfont}

\title{Overcoming Thermal Noise with Quantum Imaging with Undetected Photons}

\author[1]{Yijia Asteria Chen}
\author[1]{Anne Bai}
\author[1]{Xun Yu}
\author[1]{Nathan Gemmell}
\author[1]{Caiyi Liu}
\author[1,2]{Jixuan Chen}
\author[1]{Yunfan Xu}
\author[1]{Vladimir Kornienko}
\author[1]{Chris Phillips}
\author[1]{Rupert Oulton}

\affil[1]{Department of Physics, Imperial College London, 
Prince Consort Rd, London SW7 2BW, United Kingdom}

\affil[2]{School of Physics, HH Wills Physics Laboratory, 
Tyndall Avenue, Bristol, BS8 1TL, United Kingdom}

\date{}

\begin{document}

\maketitle

\vspace{-2cm}
\begin{center}
{\scriptsize\upshape (Dated: December 15, 2026)}
\end{center}

\begin{abstract}
Infrared imaging is fundamentally constrained by thermal background radiation and detector noise, particularly when imaging objects that themselves emit strongly in the infrared. Here we demonstrate quantum imaging with undetected photons (QIUP) as an alternative approach for imaging thermally emitting objects without direct infrared detection. Using induced coherence in a nonlinear interferometer, infrared information from a heated filament and a candle's flame is transferred to the visible domain and recorded with a silicon camera. Direct comparison with a conventional infrared camera shows that QIUP enables imaging at the infrared wavelength of the object while remaining largely insensitive to its thermal emission, preserving object structure under conditions where conventional infrared imaging saturates.
\end{abstract}

\section{Introduction}
 Infrared (IR) imaging is important for a wide range of applications, including industrial inspection and biomedical imaging \cite{IRIndustrial, IRImaging, 2020_Bec_IR_applications}. In particular, the light in the 2.5 to 12~$\mu$m range corresponds to fundamental molecular vibrational modes and is therefore often referred to as the molecular fingerprint region, enabling chemically specific imaging and spectroscopy \cite{Stuart2004}. Despite these advantages, infrared imaging faces fundamental challenges at the detection stage. Direct infrared detectors rely on narrow-bandgap semiconductor materials, which suffer from high dark current and excess noise. In many practical situations performance is limited to background-limited infrared photodetection (BLIP), where fluctuations of ambient thermal radiation dominate the noise floor and restrict sensitivity \cite{BLIP2002}. Moreover, strong emitters can  saturate infrared cameras, degrade image quality, and further limit the available detection dynamic range. On the technical side, the need for detector cooling, limited pixel counts, and high cost also restrict the practical deployment of infrared cameras.

Several attempts have been made to reduce the noise in imaging. In ghost imaging, a detector array was replaced by a single pixel (``bucket'') detector, and the image information was reconstructed from correlations between the bucket detector signal and either a spatially resolved reference beam or a set of known spatial illumination patterns \cite{GhostIMG2012}. Quantum and classical ghost imaging exploit these correlations to form images indirectly, but still fundamentally require detection of the probing IR photon \cite{IntroGhostIMG}. Transmissive quantum ghost imaging at infrared wavelengths becomes particularly challenging for thermally emitting objects, as the probing or heralding detector can be overwhelmed by thermal background radiation, effectively blinding the detection channel. Consequently, although different ghost-imaging implementations employ different correlation and reconstruction schemes, their performance ultimately depends on distinguishing the probing infrared light from the thermal background. While computational ghost imaging avoids single-photon detection, it remains constrained by the relative brightness of the illumination source compared to the thermal emission of the object, which limits applicability at longer wavelengths for self-luminous targets \cite{ComGhost2010}.

Alternative approaches have been explored to bypass these limitations. Coherent anti-Stokes Raman scattering (CARS) and up-conversion imaging transfer infrared information to the visible using nonlinear optics, but require demanding laser configurations, including high-intensity pulsed excitation and suffer from low conversion efficiency or non-resonant background \cite{Evans2008}. When imaging self-emitting heated objects, such as in combustion diagnostics via CARS or planar laser-induced fluorescence (PLIF) \cite{Ehn2017}, the background thermal radiation is also up-converted, setting the lower limit on the dynamic range of the system \cite{2018_UpConversion_ThermalNoise}. 

Quantum imaging with undetected photons (QIUP) \cite{Lemos2014} similarly relies on a nonlinear optical process to avoid the direct detection of infrared light. This is enabled by induced coherence without induced emission \cite{PhysRevA.44.4614}, where the detection is interferometric in nature and infrared information is encoded in the quantum-mechanical probability amplitudes rather than in the detected up-converted infrared light.

QIUP allows silicon cameras to be used for infrared imaging and can substantially reduce the influence of incoherent infrared background radiation on the detected signal \cite{Qian2023_ThermalResilience}. This may be applied to combustion diagnostics, where flames and hot gases produce strong thermal emission that masks the spectral signatures (absorption and emission lines) used for diagnostic purposes. Here, QIUP could offer multi-dimensional spatial (2D) and spectral imaging while reducing the system cost and complexity.

In this work, we experimentally compare conventional direct infrared imaging and QIUP imaging using a heated tungsten filament as a controlled thermal emitter. In addition, we demonstrate qualitative imaging of a flaming candle, highlighting the applicability of QIUP to dynamic, self-luminous thermal sources.

\section{Theory} \label{Sec:Theory}
 
A nonlinear crystal, pumped by a coherent laser, generates pairs of signal and idler photons via spontaneous parametric down-conversion (SPDC) \cite{PhysRevA.44.4614} at frequencies $\omega_s$ and $\omega_i$, respectively, satisfying energy conservation $\omega_p=\omega_s+\omega_i$. We consider a folded geometry, where all three beams pass through the same nonlinear crystal twice, similar to Ref.~\cite{Ramelow_2020_MicroscopyWithQIUP, PhysRevApplied.15.034019}. A partially-transmitting object placed in the idler beam reduces the mutual coherence between the two signal fields, which reduces the visibility of interference fringes viewed at the signal wavelength.

Both the environment and a heated object itself can emit incoherent thermal infrared light. When incoherent thermal radiation enters the nonlinear crystal, both SPDC and up-conversion processes take place \cite{Kitaeva_Brightness_2014}. The mean number of detected photons, $N_v$, is then given by
\begin{align}
N_v = 2 \gamma^2 \Big[ \left( 1 + n_{th,1} \frac{1+ T}{2} + n_{th,2} \frac{1 - T}{2} \right) + \sqrt{T} \left( 1 + n_{th,1} \right) \cos\psi  \Big] \; , 
\label{Eq:Nv}
\end{align}
where $\gamma$ is the parametric gain, $T$ is the power transmittance at idler wavelength, $\psi$ corresponds to the phase in idler arm, and $n_{th,j}$ is the number of thermal photons per radiation mode incident onto a crystal in the first ($j=1$) and second ($j=2$) pass of the pump through the crystal~\cite{2023_Yue_Ma_ThermalBG}. $n_{th,j}(\omega)$ is the Bose-Einstein distribution:
\begin{align}
n_{th,j}(\omega) = {\left( {\exp \left( \frac{\hbar \omega}{k_B \mathcal{T}_j}\right) - 1} \right)}^{-1} \; .
\label{Eq:nThBoseEinstein}
\end{align}
where ${\mathcal{T}_j}$ is temperature seen by each pass of the interferometer. On the first pass, the interferometer is seeded by photons at room temperature, where $n_{th,1} \approx 10^{-15}$ at 1.5~$\mu$m wavelength. On the second pass, the interferometers sees the object in the idler arm, which may be at an elevated temperature introducing additional thermal noise $n_{th,2}\gg n_{th,1}$ to the QIUP system. In this case, the single-mode visibility of the interference pattern is~\cite{2023_Yue_Ma_ThermalBG}:
\begin{align}
    V =\frac{N_{v,max}-N_{v,min}}{N_{v,max}+N_{v,min}} 
    = \frac{2\sqrt{T}}{(1+T)+(n_{th,2}+1)(1-T)} \; . 
\label{Eq:Visibility}
\end{align}

\begin{figure}[H]
    \centering
    \includegraphics[width=1\linewidth]{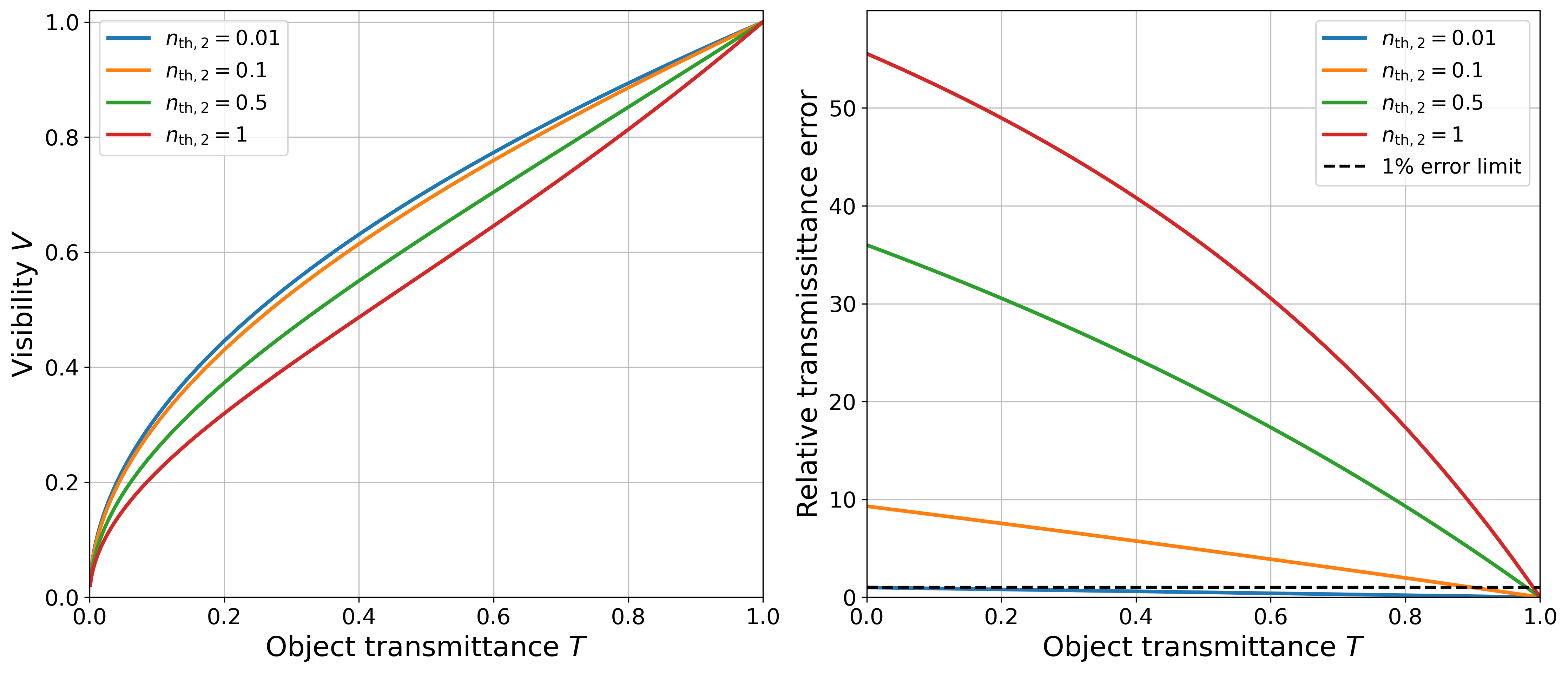}
    \caption{Visibility and corresponding transmittance error as a function of object transmittance for different thermal photon numbers incident on the crystal during the second pass of the pump: \(n_{\rm th,2}=0.01,\ 0.05,\ 0.1\) and \(0.5\). (a) Visibility \(V\) as a function of object transmittance \(T\). (b) Relative transmittance error with the dashed line indicating the 1\% error level.}
    \label{fig:V_T}
\end{figure}

Thermal light ($n_{th,2}$) incident on the crystal from the object on the second pass of the pump can increase the mean background level of the camera readings and affect visibility (Fig.~\ref{fig:V_T}). If an observer does not have access to information about the value of $n_{th}$, the reconstructed transmittance value $T_0=\sqrt{V}$ (assuming ${n_{th,2}=0}$) will differ from the actual object's transmittance,~$T$. This discrepancy can be represented by the relative transmittance error defined as \(T_{\mathrm{error}}=(T_0-T)/T_0\).

%  T_error   n_th    Temp for 1550nm    6um     8um    10um
%    10      0.1              3900      1000    750    600
%    5       0.05             2800      800     600    470
%    2       0.02             2400      600     460    365
%    1       0.01             2000      520     390    310

% obtained from Eq.~\ref{Eq:T_err}

As shown in Fig.~\ref{fig:V_T}, thermal noise leads to the relative error increasing monotonically as the object approaches full opacity ($T=0$). The largest absolute error ($\lvert T-T_0\rvert$) is observed for partially-transparent objects.
For \(n_{\rm th,2}=0.01\), corresponding to a temperature of approximately 2000~K at 1550~nm, the transmittance error remains below 1\% across the transmission range. However, as \(n_{\rm th,2}\) increases to 0.1, the error approaches 10\% at low transmission, corresponding to an object temperature of approximately 3900~K.
For values of $n_{th,2}$ of order unity and above, first moments (Eqs.~\ref{Eq:Nv} and \ref{Eq:Visibility}) are no longer sufficient, and the variance of visibility/contrast must also be computed to assess the impact of thermal noise on measurement error.
The contrast of the interference pattern remains unaffected by the thermal noise, as its contribution does not depend on the phase $\psi$.

For comparison, the total power~$P_\Sigma$ of black-body radiation recorded by a direct infrared detector in narrow ranges of wavelengths $(\Delta\lambda\ll\lambda)$ and solid angles $(\Delta\Omega\ll1)$ is:

\begin{align}
P_\Sigma \approx 6h\nu\frac{\Delta\Omega}{2\pi} \, \frac{A_{det}}{3\lambda^2/2\pi} \, \nu \, \frac{\Delta\lambda}{\lambda} \, n_{th,2} \; .
\label{Eq:DirectIRdetection}
\end{align}
where $A_{det}$ is the detector surface area.

The resilience of QIUP to thermal background, compared with direct infrared intensity detection schemes, thus arises from two distinct features. First, spontaneous parametric down-conversion is seeded by zero-field vacuum fluctuations, which at 1.55~$\mu$m wavelength and room temperature dominate thermal fluctuations by a factor of $1/n_{th,2}\sim10^{13}$ in terms of the mode occupation number or, equivalently, effective spectral radiance \cite{Lemieux_RadiationStandard_2019,Kitaeva_Brightness_2014}. Second, QIUP recovers an image from a phase-sensitive induced coherence signal, such that uncorrelated thermal light does not contribute to the mean phase-dependent term.

\section{Method}
\begin{figure}[H]
\centering
\includegraphics[width=1\linewidth]{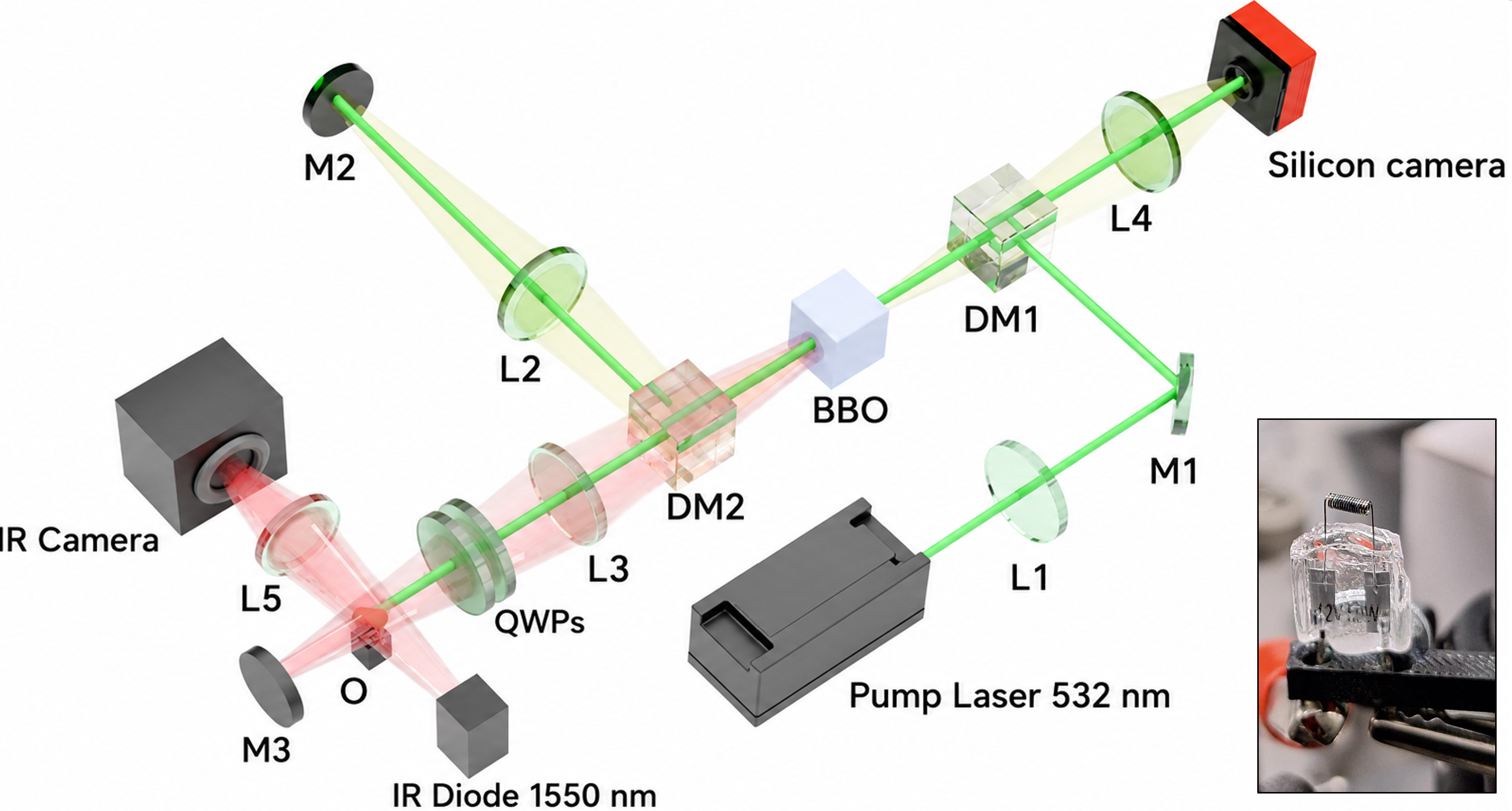}
\caption{Induced-coherence imaging setup with phase modulation in the idler arm and visible detection of the signal photons. A parallel infrared path provides a classical reference.The filament is shown at the bottom right.}
\label{fig:SetUp}
\end{figure}

Our experimental set-up is shown in Figure~\ref{fig:SetUp}. Photon pairs are generated via type-I spontaneous parametric down-conversion (SPDC) in a 3-mm long beta barium borate (BBO) crystal (Thorlabs NLCQ8) pumped by a continuous-wave 532~nm laser (Roithner LaserTechnik GmbH CW532-050) with a beam waist of approximately 3~mm at the crystal. The 1550~nm idler beam propagates along an object arm, where it interacts with the object and is reflected by a mirror. Both the pump and the 800~nm signal beam propagate along a separate reference arm and are similarly reflected back towards the crystal.
The reflected fields all return through the crystal. After spectral filtering, the signal beam is detected with a silicon CMOS camera (Thorlabs CS165MU/M), carrying the amplitude and phase information on the object's transmittance encoded by the idler field. Both the object and the camera are in the far-field of the crystal. In parallel, a conventional infrared imaging path oriented at $90^\circ$ with respect to the idler beam is used to record the transmitted intensity as a classical baseline. Here, we use a commercial InGaAs camera (Xenics Xeva 1.7 320 TE1 CL 60) and an infrared light-emitting diode (LED, Thorlabs LED1550E) to illuminate the object.

The relative phase between the two interfering pathways is controlled by two quarter-wave plates (QWP) placed in the idler arm, allowing for phase modulation without altering the spatial mode. During forward propagation, the first, fixed QWP converts the idler beam polarization from linear to circular; the second QWP converts light from circular to a linear polarization depending on the orientation of the second QWP. On the return propagation, the polarization change introduced by the QWPs is undone. Thus, by rotating the second QWP, a controlled phase shift is introduced between the idler beams (from first and second path of the pump through the crystal) without changing its polarization or spatial properties, resulting in sinusoidal modulation of the detected signal intensity \cite{1994PhaseShift}. The visibility is extracted by performing a fast Fourier transform (FFT) along the phase scan for each pixel of the camera image. In the processed data, absorbing objects are seen as regions with reduced visibility\cite{2023_Pearce_Practical_QIUP}.

The filament was extracted from a 50~W 12~V tungsten bulb. We control the amount of thermal light by changing the voltage applied to a filament. As the filament was no longer in vacuum, we had to limit the range of applied voltages to ${\sim}1$~V to avoid oxidation.

\section{Results}

\begin{figure}[H]
    \centering
    \includegraphics[width=1\linewidth]{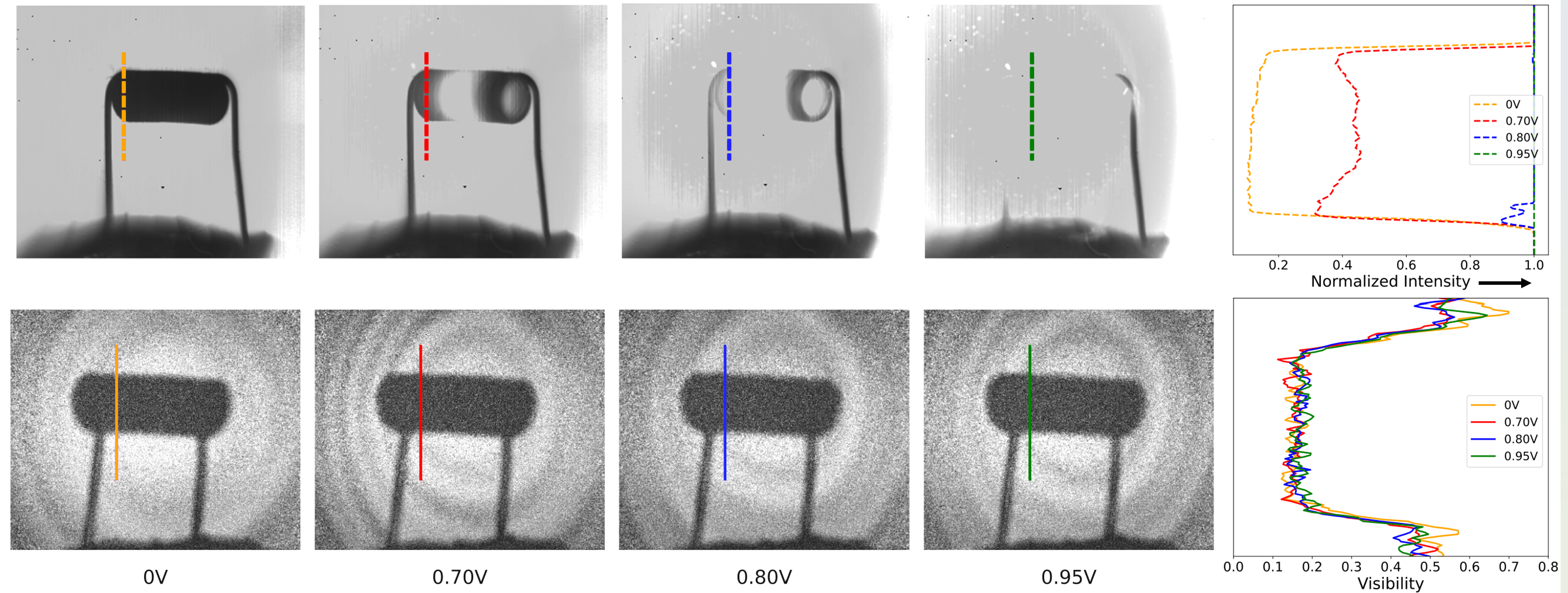}
    \caption{Imaging of a heated filament at increasing applied voltages. Top row: normalized infrared intensity images recorded by an InGaAs camera at different calibrated background levels. Bottom row: corresponding visibility images reconstructed from phase-dependent measurements, showing robust object contrast. Right: normalized intensity across IR images (top) and visibility across QIUP images (bottom). Both values correspond to the object's power transmittance.}
    \label{fig:IRcameraVsQIUP}
\end{figure}

Figure~\ref{fig:IRcameraVsQIUP} compares conventional direct infrared imaging % based on normalized intensity
with visibility-based quantum imaging as the thermal background level is increased. Reconstructed object's transmittance maps along with the line profiles are shown. The top row presents normalized intensity maps of the heated filament recorded by the InGaAs camera, equal to the reconstructed transmittance $T$ of the object. As the background intensity increases, the contrast of such maps rapidly degrades until the filament becomes indistinguishable from the background. This situation leads to incorrect values of $T=1$ in the cross-section profiles due to the camera's saturation. The elevated intensity observed at the edges of the infrared images (for example, for $0.8$~V or $0.9$~V) is an artifact arising from  camera saturation and normalization by a reference image without the filament. To achieve the same contrast in filament images at elevated thermal background levels, an attenuator can be installed in front of the infrared camera. To preserve the signal-to-noise ratio, this would in turn require either increasing the power of the infrared illumination LED, $P_\textrm{LED}$, or to increase the acquisition time, $t_\textrm{exp}$. We measured the ratio $P_\textrm{LED}(V)/P_\textrm{LED}(0) = t_\textrm{exp}(V)/t_\textrm{exp}(0)$ in a separate experiment, and found that it rises exponentially owing to the rapidly increasing thermal emission from the heated filament, reaching ${\gtrsim}100$ at 1~V. This makes direct infrared imaging under a strong thermal background prohibitively slow.

The bottom row in Figure~\ref{fig:IRcameraVsQIUP} shows the corresponding QIUP images recorded on the silicon camera. The visibility maps preserve the information on filament geometry and spatial extent across all tested conditions. The line profiles demonstrate that the reconstructed object transmittance remains constant for the QIUP data. 
This demonstrates that the extracted visibility is largely insensitive to the incoherent thermal emission that dominates intensity-based infrared detection, as discussed in Section~\ref{Sec:Theory}, allowing robust imaging despite a strong thermal background. The visibility-based QIUP images remain largely unaffected by the increasing thermal background, maintaining high image contrast without requiring a corresponding increase in exposure time.

To investigate the level of thermal power that produces an up-converted signal with intensity comparable to that of the SPDC, a 1.5~$\mu\mathrm{m}$ light from a superluminescent diode (SLD) was injected into the nonlinear interferometer from the object's position. The comparison of SLD and heated filament under experimental conditions shows that the filament produces an approximately 3000 times weaker increase in SPDC intensity than SLD. This substantial difference demonstrates that the thermal emission from the heated filament is far too weak to generate a measurable seeding effect within the nonlinear interferometer. 

\begin{figure}[H]
    \centering
    \includegraphics[width=0.9\linewidth]{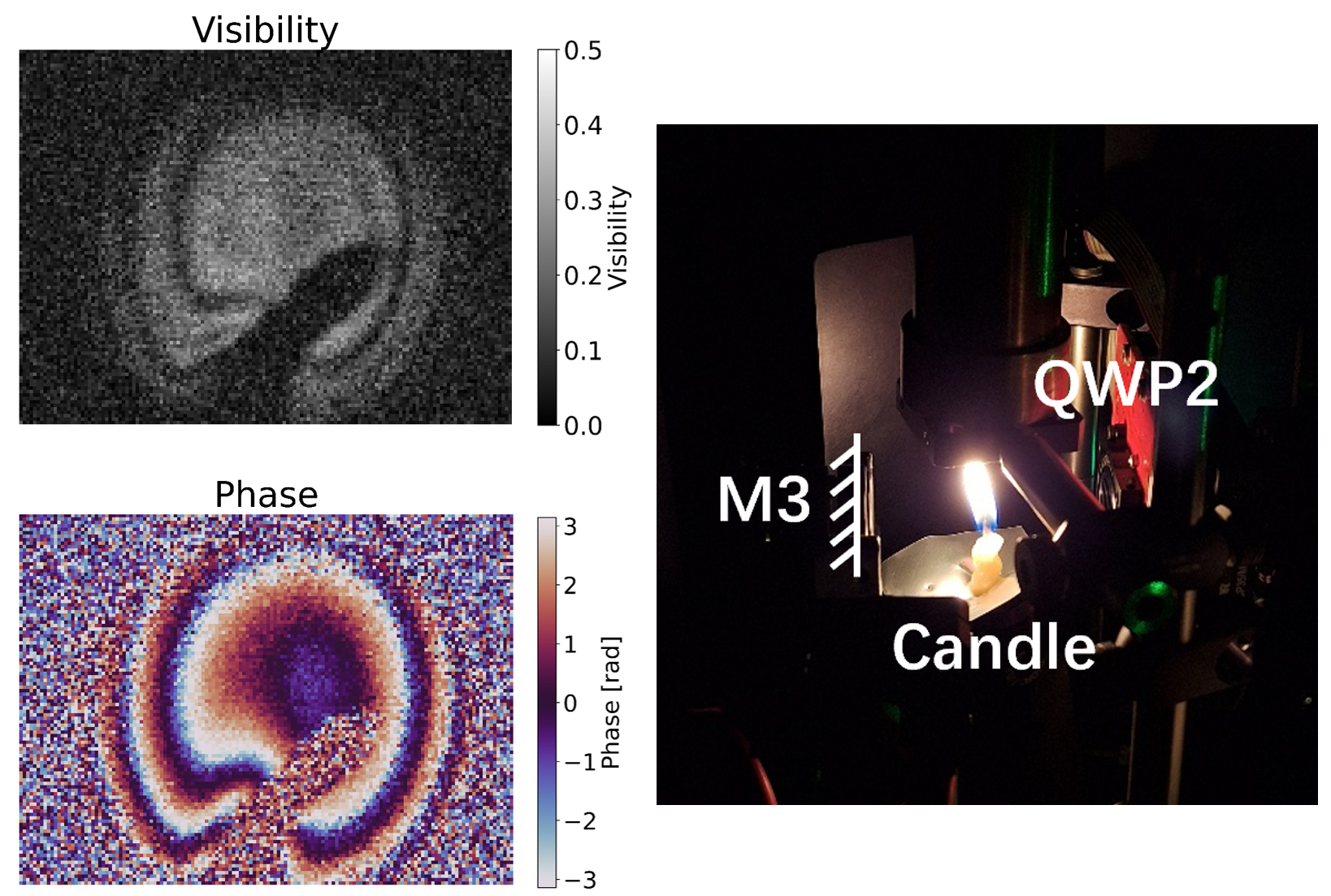}
    \caption{Visibility-based imaging through a burning candle flame. The reconstructed visibility image and corresponding contrast are shown on the left, while a photograph of the candle flame recorded in the laboratory is shown on the right. The visibility reconstruction preserves the object structure in the presence of strong thermal emission and flame-induced phase fluctuations.}
    \label{fig:candle}
\end{figure}

A burning candle flame was subsequently investigated as a strongly thermal-emitting and dynamically varying source. Figure~\ref{fig:candle} shows the reconstructed visibility image obtained through the flame, together with the corresponding image contrast and a photograph of the experimental configuration.

Compared with the heated filament, the candle flame introduces not only strong thermal emission but also continuously varying refractive-index fluctuations caused by temperature gradients and convection of the surrounding air. These fluctuations change the optical path length through the flame and therefore introduce time-dependent phase variations in the interference signal. In addition, the wick itself moves, making the candle a more challenging object for phase scanning.

As the quarter-wave plate is rotated, the measured intensity therefore changes not only with the applied phase shift but also with the changing state of the flame and wick. This affects the single-pixel Fourier analysis, which assumes that the object and thermal background distribution remains unchanged throughout the phase scan, and results in residual shadow features and background fringe patterns, particularly around the flame and wick.

Nevertheless, the object structure remains identifiable, indicating that the visibility extraction is substantially more robust to dynamic thermal disturbances than direct intensity detection. The remaining artifacts highlight the importance of faster phase acquisition for imaging rapidly varying thermal scenes.

\section{Discussion}
The observed robustness of the visibility images is consistent with the theoretical prediction of Eq.~\ref{Eq:Visibility}. At 1550~nm, the thermal photon occupation number remains extremely small even for the elevated temperatures considered here, so thermal emission contributes negligibly to the measured visibility. Consequently, incoherent thermal radiation that degrades conventional infrared intensity measurements has little effect on the reconstructed QIUP images.

The candle-flame measurements further demonstrate that thermal environments primarily affect the measured phase through refractive-index variations rather than directly reducing the visibility. Temperature gradients within the flame and convection introduce spatially and temporally varying optical path length changes, resulting in corresponding variations in the shape of the interference fringes. However, the visibility retrieval remains capable of recovering object information. The residual artifacts observed in the reconstructed visibility images originate mainly from the finite acquisition time of the sequential phase-scanning process. Since the flame evolves during the measurement cycle, the assumption of a stationary object during Fourier-based visibility extraction is no longer fully satisfied, resulting in shadow-like features and residual fringe patterns.

These limitations can be addressed through faster phase retrieval approaches. As demonstrated in the Visualization~1 (supplementary video available at \href{https://doi.org/10.82186/qdx06-ecm80}{https://
doi.org/10.82186/qdx06-ecm80}) using a similar QIUP configuration with a tilted-fringe interferometric approach, video-rate acquisition enables the rapid extraction of visibility information and allows the candle wick structure to be clearly resolved despite the dynamic flame environment \cite{Pearce2024}.

From a practical perspective, QIUP enables infrared probing while relying solely on visible-light detection, avoiding the need for infrared detectors and their associated limitations. The implementation used here requires only simple phase modulation, making the technique experimentally accessible. This suggests potential applications in thermally emitting environments, with future work focusing on faster acquisition and operation under more challenging conditions, including turbulent environments and stronger scattering.

\section{Conclusion}

We have experimentally demonstrated quantum imaging with undetected photons for imaging thermally emitting objects using visible-light detection. By transferring infrared object information to the visible domain, the technique enables imaging at wavelengths where thermal emission is naturally present while avoiding the thermal background that limits conventional infrared detectors.

Measurements of a heated tungsten filament and a candle flame show that object structure can be recovered even in environments dominated by thermal emission and dynamic fluctuations. These results highlight the potential of QIUP as an alternative approach for infrared imaging in situations where the object itself is a strong thermal emitter, opening opportunities for imaging and sensing in spectral regions that are otherwise challenging for direct infrared detection.

These results suggest that QIUP may be useful in combustion diagnostics, where strong thermal emission can obscure spectral features used to determine gas composition. By enabling imaging in such environments using visible-light detection, QIUP could enable wide-field spectrally resolved imaging while reducing alignment complexity and cost \cite{Ehn2017}.

\section*{Data Availability Statement}
The dataset generated and analysed in this study is available in Imperial College London's Helix Research Data Repository at \href{https://doi.org/10.82186/qdx06-ecm80}{https://doi.org/10.82186/qdx06-ecm80}.

\bibliographystyle{unsrtnat}
\bibliography{Thermal}

\end{document}